\ifdefined\XeTeXversion\else\pdfoutput=1\fi
\documentclass[11pt,letterpaper]{article}
\usepackage[margin=0.81in]{geometry}
\usepackage{titlesec}
\titlespacing*{\section}{0pt}{1.6ex plus .3ex minus .2ex}{0.6ex}
\titlespacing*{\subsection}{0pt}{1.2ex plus .2ex minus .1ex}{0.5ex}
\usepackage{amsmath,amssymb,amsthm,mathtools}
\usepackage{enumitem}
\usepackage{xcolor}
\usepackage{tikz}
\usetikzlibrary{arrows.meta,positioning,decorations.pathreplacing,backgrounds,calc}
\usepackage[margin=18pt,font=small,labelfont=bf]{caption}
\usepackage[colorlinks=true,linkcolor=blue!50!black,citecolor=blue!50!black,urlcolor=blue!50!black]{hyperref}
\hypersetup{pdftitle={Induced-Universal Graphs for Bounded-Degree Planar Graphs},pdfauthor={Noy Rotbart}}

\newtheorem{theorem}{Theorem}
\newtheorem{proposition}[theorem]{Proposition}
\newtheorem{lemma}[theorem]{Lemma}
\newtheorem{corollary}[theorem]{Corollary}
\theoremstyle{remark}
\newtheorem{remark}[theorem]{Remark}

\newcommand{\la}{\mathcal{L}}

\title{Induced-Universal Graphs for Bounded-Degree Planar Graphs}
\author{Noy Rotbart\\ {\small Churney, Copenhagen, Denmark}\\ {\small\texttt{noy@churney.io}}}
\date{}

\begin{document}
\maketitle

\begin{abstract}
We construct an explicit induced-universal graph on $n \cdot \Delta^{O(1)}$ vertices for all $n$-vertex planar graphs of maximum degree at most $\Delta$. Equivalently, these graphs admit adjacency labels of $\log n + O(\log \Delta)$ bits with $O(\log \Delta)$-time decoding, which is optimal up to an additive constant for every fixed $\Delta$. This eliminates the super-constant overhead of the $(1 + o(1))\log n$ bound of Dujmovi\'c et~al.\ (JACM 2021) and the $\log n + O(\log\log n)$ bound of Rotbart (2026) for all bounded-degree planar graphs, and improves on both whenever $\Delta = (\log n)^{o(1)}$. The proof combines Capalbo's sparse universal graph with the fact that planar graphs have asymptotic dimension~$2$, and extends to $k$-planar graphs of bounded degree.
\end{abstract}

\section{Introduction}

An \emph{adjacency labeling scheme} for a family $\mathcal{F}$ of graphs gives every vertex $x$ of every $G \in \mathcal{F}$ a bit string $\la(x)$, its \emph{label}, such that a fixed \emph{decoder} can tell from $\la(x)$ and $\la(y)$ alone whether $x$ and $y$ are adjacent. Kannan, Naor and Rudich~\cite{KNR92} observed that labels of $b$ bits exist if and only if there is a graph $U$ on $2^b$ vertices that contains every $G \in \mathcal{F}$ as an induced subgraph; such a $U$ is \emph{induced-universal} for $\mathcal{F}$.

For $n$-vertex planar graphs, at least $\log n$ bits are needed. After Gavoille and Labourel~\cite{GL07} gave $2\log n + O(\log\log n)$ bits, Dujmovi\'c, Esperet, Gavoille, Joret, Micek and Morin~\cite{DEGJMM21} broke the $2\log n$ barrier down to $(1 + o(1))\log n$ bits (via planar product structure), and the current best upper bound for general planar graphs is $\log n + O(\log\log n)$~\cite{Rot26b}. Optimal $\log n + O(1)$ labels were known for trees~\cite{ADK17} and bounded-degree outerplanar graphs~\cite{AR14}, both classes of bounded treewidth. For planar graphs of maximum degree $\Delta$, the best known degree-specific bound is $\frac{\lceil \Delta/2 \rceil + 1}{2}\log n + O(\log\log n)$~\cite{AR14}. Capalbo~\cite{Cap02} built a graph with $O_\Delta(n)$ vertices and edges that contains every such graph as a (not necessarily induced) subgraph, but his graph contains cliques of size $\Theta(\sqrt{n}/\log^2 n)$ and so gives no small induced-universal graph.

\begin{theorem}\label{thm:main}
For all $n \ge 1$ and $\Delta \ge 2$, the $n$-vertex planar graphs of maximum degree at most $\Delta$ have an explicit induced-universal graph with $n \cdot \Delta^{O(1)}$ vertices. Equivalently, they have adjacency labels of $\log n + O(\log \Delta)$ bits, and the decoder runs in $O(\log \Delta)$ time on a word RAM. In particular, for every fixed $\Delta$ the label size is $\log n + O(1)$ bits with $O(1)$-time decoding.
\end{theorem}

\paragraph{The idea.}
Capalbo maps every planar graph of maximum degree $\Delta$ into a fixed graph $T''$ of degree $\Delta^{O(1)}$ whose vertices we call \emph{bags}. Neighbors of $G$ go to equal or adjacent bags, and a bag at height $h$ receives at most $M(h) \approx 2^{h/2}/h^2$ vertices. We show in Section~\ref{sec:capalbo} that a label can afford the name of a bag plus \emph{two} numbers below $\Delta^{O(1)} M(h)$, and no more. A vertex can therefore not store its own position and the positions of its neighbors. Instead, we cover the edges of $G$ by small \emph{clusters} such that every vertex lies in at most two of them (Lemma~\ref{lem:cover}). Using a $3$-orientation of $G$, a label then holds the bag, one short name for each of the vertex's two clusters, its rank in each cluster, and for each of its at most three out-neighbors just its rank and a single-step $T''$-neighbor index ($O(\log \Delta)$ bits in total). Two vertices are adjacent if and only if an out-entry of one matches a cluster name, bag, and rank of the other. The cover with two clusters per vertex comes from the theorem of Bonamy et~al.~\cite{BBEGLPS24} that planar graphs have asymptotic dimension~$2$. Since planarity enters only through these two results and bounded degeneracy, the same bound holds for $k$-planar graphs of bounded degree (Corollary~\ref{cor:kplanar}).

\paragraph{Notation.}
All logarithms are base $2$. For a graph $G$, $d_G$ is the shortest-path distance, and the \emph{weak diameter} of a set $S \subseteq V(G)$ is $\max_{u, v \in S} d_G(u, v)$. We may assume $\Delta \ge 3$.

\section{Two Tools}

\subsection{Capalbo's Bags}\label{sec:capalbo}

The following proposition restates Capalbo's construction~\cite{Cap02}, tracking the dependence on $\Delta$; we recall how it follows from his paper right after the statement.

\begin{proposition}[Capalbo~\cite{Cap02}]\label{prop:capalbo}
For all $\Delta \ge 3$ and $n \ge 1$ there is an explicit graph $T''$ of maximum degree $D_{T''} = \Delta^{O(1)}$, whose vertices we call bags, with a height function $h : V(T'') \to \{1, \dots, \lceil \log(7n) \rceil\}$ such that:
\begin{enumerate}[label=(\arabic*),itemsep=1pt,topsep=2pt,leftmargin=1.8em]
  \item there are $O(h^2 n / 2^h)$ bags of height $h$;
  \item adjacent bags differ in height by at most $396\lceil \log \Delta \rceil$;
  \item every $n$-vertex planar graph $G$ of maximum degree at most $\Delta$ has a map $g : V(G) \to V(T'')$ such that for every edge $xy$ of $G$ the bags $g(x)$ and $g(y)$ are equal or adjacent, and every bag $b$ receives at most $M(h(b))$ vertices, where $M(h) := \lceil C_0 \, 2^{h/2}/h^2 \rceil$ for an absolute constant $C_0$;
  \item a bag of height $h$ can be named by $\log n - h + 2\log h + O(1)$ bits, and from its name one can compute its height and its $i$-th neighbor in $O(\log \Delta)$ time on a word RAM.
\end{enumerate}
\end{proposition}

\begin{proof}[Proof of Proposition~\ref{prop:capalbo}]
We follow~\cite[Sections~2--4]{Cap02} with $N := 7n$. The construction follows a recursive separator decomposition. Bhatt, Chung, Leighton and Rosenberg~\cite{BCLR89} map every bounded-degree planar graph into a tree-like graph $T$ in which a node of height $h$ receives $O(2^{h/2})$ vertices, roughly the separator of a part with $2^h$ vertices. Capalbo splits every node of height $h$ into $\Theta(h^2)$ bags that receive $O(2^{h/2}/h^2)$ vertices each, while keeping the degree bounded.

\emph{The bag graph.} Let $\hat{T}$ be a complete binary tree on $N$ vertices, so heights range over $1, \dots, \lceil \log N \rceil$ and there are $O(N/2^h)$ vertices of height $h$. The graph $T$ joins every vertex of $\hat{T}$ to each of its ancestors within distance $11$. Thus $T$ has bounded degree, and adjacent vertices of $T$ differ in height by at most $11$. Next, replace each vertex $y$ of $T$ by a complete binary tree $T_y$ of height $\lceil 2\log h(y) \rceil$, which has $\Theta(h(y)^2)$ vertices, all of which get height $h(y)$. The graph $T'$ keeps the edges of every $T_y$, joins all vertices of the top $11$ levels of $T_y$ and $T_z$ whenever $yz$ is an edge of $T$, and then recursively joins the left children, and the right children, of any two joined vertices. Then $T'$ has bounded degree (an absolute constant), and adjacent vertices of $T'$ differ in height by at most $11$. Finally, set $r_\Delta := 36\lceil \log \Delta \rceil$, and let $T''$ join any two vertices at distance at most $r_\Delta$ in $T'$. Each vertex of $T$ of height $h$ yields $\Theta(h^2)$ bags, which gives~(1). The maximum degree of $T''$ is at most $\Delta(T')^{r_\Delta} = \Delta^{O(1)}$, and a walk of $r_\Delta$ steps in $T'$ changes the height by at most $11 r_\Delta = 396\lceil \log \Delta \rceil$, which gives~(2).

\emph{The map.} Let $G$ be planar with maximum degree at most $\Delta$. Following~\cite[Theorem~4.1]{Cap02}, replace every vertex $x$ of degree $d > 3$ by a binary tree $K_x$ with $\lceil d/2 \rceil$ leaves, each leaf taking two of the edges of $x$, in the order of the planar embedding. This gives a planar graph $G'$ of maximum degree $3$ with at most $n + 2|E(G)| \le 7n = N$ vertices. Let $\rho(x)$ be the root of $K_x$. Since $K_x$ has height at most $\lceil \log \Delta \rceil - 1$, adjacent vertices $x, y$ of $G$ satisfy $d_{G'}(\rho(x), \rho(y)) \le 2\lceil \log \Delta \rceil$. Capalbo's Proposition~3.4~\cite{Cap02} gives a map $g' : V(G') \to V(T')$ that sends adjacent vertices of $G'$ to vertices at distance at most $18$ in $T'$, and sends at most $O(h^8 2^{h/4})$ vertices to an interior vertex of height $h$ of a tree $T_y$, and at most $O(h^{-2} 2^{h/2})$ to a leaf. Since $h^{10} 2^{-h/4}$ is bounded, both are at most $M(h)$ for a suitable absolute constant $C_0$. Then $g := g' \circ \rho$ sends adjacent vertices of $G$ to vertices at distance at most $18 \cdot 2\lceil \log \Delta \rceil = r_\Delta$ in $T'$, that is, to equal or adjacent bags of $T''$. Since $\rho$ is injective, every bag receives at most $M(h)$ vertices, which gives~(3).

\emph{Names of bags.} A bag of height $h$ is a pair $(y, y')$ of a vertex $y$ of height $h$ in $\hat{T}$, named by $\log(N/2^h) + O(1)$ bits, and a vertex $y'$ of $T_y$, named by $2\log h + O(1)$ bits. A step in $T'$ is a constant number of bit operations on $(y, y')$, so the $i$-th neighbor in $T''$ is found in $O(r_\Delta) = O(\log \Delta)$ time, which gives~(4).
\end{proof}

By~(2) there is a bound $R = \Delta^{O(1)}$ with $M(h(a)) \le R \cdot M(h(b))$ for all adjacent bags $a, b$.

\paragraph{The budget (differential sizing).}
As in~\cite{AR14}, we use \emph{differential sizing} across the heights of $T''$: vertices at different heights allocate different bit-widths to their bag name and local coordinates. Let $x$ be a vertex in a bag of height $h$. Naming the bag costs $\log n - h + 2\log h + O(1)$ bits, and a number below $\Delta^{O(1)} M(h)$ costs $\frac{1}{2}h - 2\log h + O(\log \Delta)$ bits. The bag and \emph{two} such numbers therefore cost
\[
  (\log n - h + 2\log h) + 2\bigl(\tfrac{1}{2}h - 2\log h\bigr) + O(\log \Delta) \;=\; \log n - 2\log h + O(\log \Delta)
\]
bits: the terms in $h$ cancel, and $2\log h$ bits are left over. With $t$ numbers instead of two, the cost is $\log n + (\frac{t}{2} - 1)h + O(\log h + \log \Delta)$, which for $t = 3$ is already $\frac{3}{2}\log n$ near the top of $T''$. So a vertex cannot store its own number in the bag and the numbers of two or more neighbors. Our scheme uses exactly two numbers per vertex, and spends the $2\log h$ spare bits on writing down $h$.

\subsection{Asymptotic Dimension}

A class of graphs has \emph{asymptotic dimension at most $d$} if for every $r$ there is a $D(r)$ such that the vertices of every graph $G$ in the class can be colored with $d + 1$ colors so that each color class splits into sets of weak diameter at most $D(r)$ that are pairwise at distance more than $r$ in $G$. Bonamy, Bousquet, Esperet, Groenland, Liu, Pirot and Scott~\cite{BBEGLPS24} proved that every proper minor-closed class, and in particular the class of planar graphs, has asymptotic dimension at most~$2$ (see also~\cite{BBEGPS20}). We use this with $r = 2$.

\begin{theorem}[Bonamy et~al.~\cite{BBEGLPS24}]\label{thm:asdim}
There is an absolute constant $D_0$ such that the vertices of every planar graph $G$ can be colored $0, 1, 2$ so that each color class is partitioned into pieces of weak diameter at most $D_0$, and any two pieces of the same color are at distance more than $2$ in $G$.
\end{theorem}

(The definition allows a vertex to get several colors; keeping only its smallest color gives the partition above.) In particular, two adjacent vertices of the same color lie in the same piece, and no vertex has neighbors in two different pieces of the same color.

\section{Clusters}

\begin{lemma}[Two clusters per vertex]\label{lem:cover}
Let $G$ be a planar graph of maximum degree at most $\Delta$, colored as in Theorem~\ref{thm:asdim}. For a piece $P$ of color $i$, let the cluster $K_P$ consist of $P$ together with all vertices of color $i - 1 \pmod 3$ that have a neighbor in $P$. Let $\mathcal{K}$ be the set of all clusters. Then:
\begin{enumerate}[label=(\arabic*),itemsep=1pt,topsep=2pt,leftmargin=1.8em]
  \item every vertex lies in one or two clusters;
  \item for every edge $xy$ of $G$, some cluster contains both $x$ and $y$;
  \item every cluster has weak diameter at most $D_0 + 2$, and therefore at most $s := \Delta^{D_0 + 3}$ vertices.
\end{enumerate}
\end{lemma}

\begin{proof}
Let $x$ have color $j$ and lie in piece $P(x)$. A cluster of a piece of color $i$ contains only vertices of colors $i$ and $i - 1$. So besides $K_{P(x)}$, the vertex $x$ can only lie in clusters of pieces of color $j + 1$, and then it has a neighbor in that piece. Since $x$ has no neighbors in two different pieces of the same color, this gives at most one more cluster, which proves~(1).

For~(2), let $x$ have color $i$ and $y$ color $j$. If $i = j$, then $x$ and $y$ lie in the same piece $P$, hence in $K_P$. If $j \equiv i + 1$, then $x$ has a neighbor in $P(y)$, so $x, y \in K_{P(y)}$. If $i \equiv j + 1$, then $x, y \in K_{P(x)}$ in the same way.

For~(3), every vertex of $K_P \setminus P$ has a neighbor in $P$, so the weak diameter of $K_P$ is at most $D_0 + 2$. Hence $K_P$ lies in a ball of radius $D_0 + 2$ around any of its vertices, and such a ball has at most $1 + \Delta + \dots + \Delta^{D_0 + 2} \le \Delta^{D_0 + 3}$ vertices.
\end{proof}

\begin{figure}[ht]
\centering
\begin{tikzpicture}[
  v0/.style={circle,draw=blue!75!black,fill=white,thick,inner sep=2.1pt},
  v1/.style={circle,draw=green!55!black,fill=white,thick,inner sep=2.1pt},
  v2/.style={circle,draw=orange!85!black,fill=white,thick,inner sep=2.1pt}
]
\node[v0,label=right:{\scriptsize color $0$}] at (4.5,1.25) {};
\node[v1,label=right:{\scriptsize color $1$}] at (4.5,0.85) {};
\node[v2,label=right:{\scriptsize color $2$}] at (4.5,0.45) {};

\node[v0] (p1) at (-2.1,-0.85) {};
\node[v0] (p2) at (-1.25,-0.15) {};
\node[v0] (x)  at (-0.45,-0.25) {};
\node[font=\scriptsize] at ($(x)+(0.05,-0.28)$) {$x$};

\node[v1] (q1) at (0.75,-0.45) {};
\node[v1] (q2) at (1.85,-0.85) {};
\node[v1] (q3) at (2.15,0.10) {};

\node[v2] (s1) at (-0.65,0.95) {};
\node[v2] (s2) at (0.35,1.65) {};
\node[v2] (s3) at (1.15,0.85) {};

\node[font=\scriptsize] at (-1.45,-0.62) {$P$};
\node[font=\scriptsize] at (1.50,-0.45) {$Q$};
\node[font=\scriptsize] at (0.25,1.20) {$S$};

\draw[thick,black!75] (p1)--(p2)--(x);
\draw[thick,black!75] (p1)--(x);
\draw[thick,black!75] (q1)--(q2)--(q3)--(q1);
\draw[thick,black!75] (s1)--(s2)--(s3)--(s1);
\draw[thick,black!75] (x)--(q1)--(s1)--(x);
\draw[thick,black!75] (p2)--(s1);
\draw[thick,black!75] (q1)--(s3);
\draw[thick,black!75] (q3)--(s3);

\begin{scope}[on background layer]
  \draw[blue!70!black,fill=blue!5,thick,rounded corners=8pt]
    (-2.60,-1.20) -- (-1.35,1.32) -- (-0.15,1.32) -- (0.10,-0.62) -- (-1.90,-1.30) -- cycle;
  \node[font=\scriptsize,blue!70!black] at (-2.65,0.05) {$K_P$};

  \draw[green!50!black,fill=green!5,thick,dashed,rounded corners=8pt]
    (-0.90,-0.55) -- (-0.45,0.15) -- (2.55,0.45) -- (2.25,-1.25) -- (-0.70,-0.75) -- cycle;
  \node[font=\scriptsize,green!45!black] at (2.85,-0.40) {$K_Q$};

  \draw[orange!85!black,fill=orange!6,thick,dotted,rounded corners=8pt]
    (-1.15,0.95) -- (0.35,2.10) -- (2.60,0.35) -- (0.75,-0.85) -- cycle;
  \node[font=\scriptsize,orange!80!black] at (1.35,1.80) {$K_S$};
\end{scope}
\end{tikzpicture}
\caption{Three pieces $P, Q, S$ of colors $0, 1, 2$ and their clusters. Each piece absorbs its neighbors of the previous color: $K_Q$ absorbs the color-$0$ vertices next to $Q$, $K_S$ the color-$1$ vertices next to $S$, and $K_P$ the color-$2$ vertices next to $P$. The vertex $x$ lies in $K_P$ and $K_Q$ only. Each of the three edges of the triangle where the pieces meet lies in a different cluster.}
\label{fig:cover}
\end{figure}
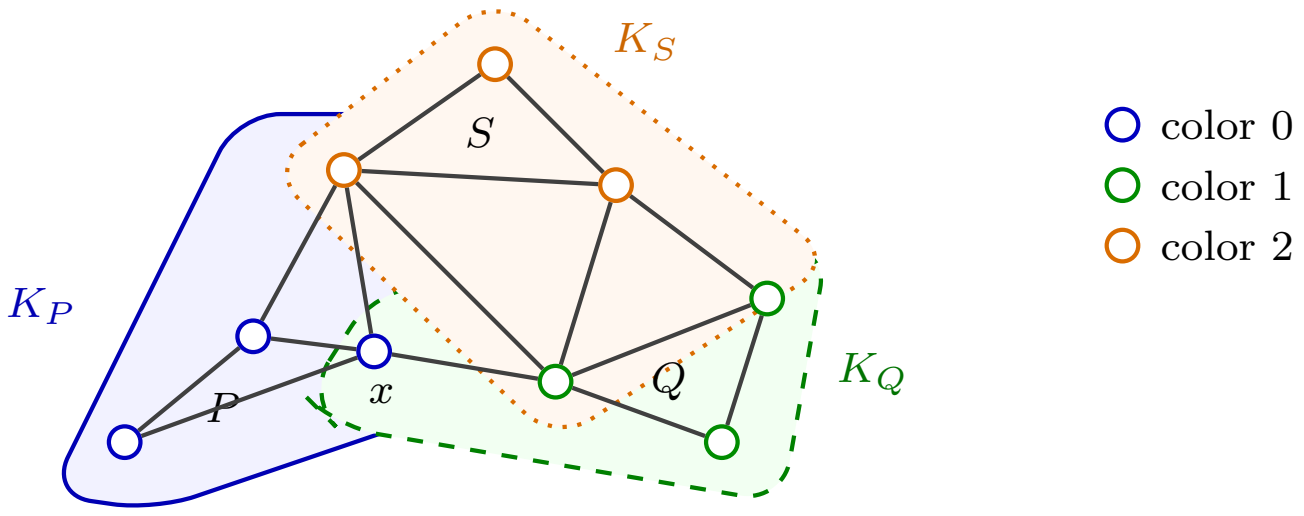

To name clusters inside labels, we give each cluster a number that is unique among the clusters meeting the same bag. Fix a map $g$ as in Proposition~\ref{prop:capalbo}, and let $M(K) := \min_{z \in K} M(h(g(z)))$ for a cluster $K$.

\begin{lemma}[Naming clusters]\label{lem:naming}
Let $c := 2 s R^{D_0 + 2} + 1 = \Delta^{O(1)}$. Every cluster $K$ can be given a name $\kappa(K) \in \{1, \dots, c\, M(K)\}$ such that two different clusters that have vertices in a common bag get different names.
\end{lemma}

\begin{proof}
Name the clusters one by one, each time picking a name not used by a cluster that meets a common bag. Fix a cluster $K$. Its vertices are at distance at most $D_0 + 2$ in $G$, so their bags are at distance at most $D_0 + 2$ in $T''$, and every bag $b$ that $K$ meets has capacity $M(h(b)) \le R^{D_0 + 2} M(K)$. A bag holds at most $M(h(b))$ vertices, each in at most two clusters, so at most $2 M(h(b))$ clusters meet it. Since $K$ meets at most $s$ bags, fewer than $2 s R^{D_0 + 2} M(K) < c\, M(K)$ clusters compete with $K$, and a free name remains.
\end{proof}

\section{The Labels}

Let $G$ be an $n$-vertex planar graph of maximum degree at most $\Delta$. Fix $g$ (Proposition~\ref{prop:capalbo}), the clusters $\mathcal{K}$ (Lemma~\ref{lem:cover}) and the names $\kappa$ (Lemma~\ref{lem:naming}). Number the vertices of each cluster $K$ from $1$ to $|K|$; this is the \emph{rank} of a vertex in $K$. Fix also an orientation of $G$ of maximum out-degree at most~$3$ (every planar graph has arboricity at most~$3$).

Let $x$ be a vertex in bag $b = g(x)$ of height $h$, and let $K_1, K_2$ be the clusters containing $x$ (with $K_2$ empty if there is only one). The label $\la(x)$ consists of:
\begin{enumerate}[label=(\alph*),itemsep=1pt,topsep=2pt,leftmargin=1.8em]
  \item the height $h$, in Elias gamma code ($2\lfloor \log h \rfloor + 1$ bits);
  \item the name of the bag $b$ ($\log n - h + 2\log h + O(1)$ bits);
  \item the names $\kappa(K_1)$ and $\kappa(K_2)$, using $0$ for an empty $K_2$. Since $M(K_i) \le M(h)$ and $c = \Delta^{O(1)}$, each fits in $\lceil \log(c\, M(h) + 1) \rceil = \frac{1}{2}h - 2\log h + O(\log \Delta)$ bits;
  \item the rank of $x$ in $K_1$ and in $K_2$, and for each of the at most three out-neighbors $z$ of $x$, a triple $(i, r, j)$: pick a cluster $K_i$ ($i \in \{1, 2\}$) containing both $x$ and $z$, let $r \in \{1, \dots, s\}$ be the rank of $z$ in $K_i$, and let $j$ be the index of $g(z)$ among the $T''$-neighbors of $b$ (a single step in $T''$, since $xz$ is an edge). Since $s = \Delta^{O(1)}$ and $D_{T''} = \Delta^{O(1)}$, this takes $O(\log \Delta)$ bits, padded to a fixed length.
\end{enumerate}

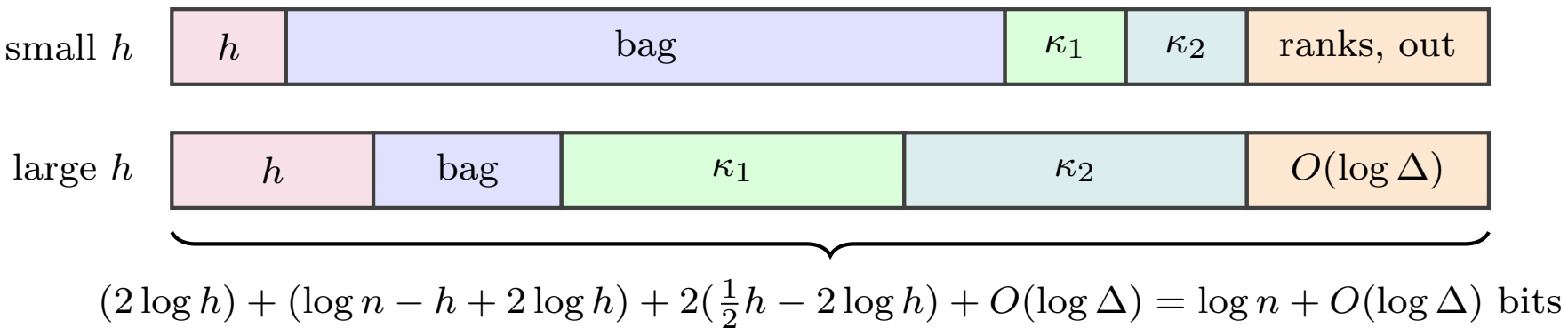
\begin{figure}[ht]
\centering
\begin{tikzpicture}[
  field/.style={draw=black!75,thick,minimum height=0.56cm,font=\scriptsize,align=center},
  lbl/.style={font=\scriptsize,anchor=east}
]
\node[lbl] at (-0.15,0.92) {small $h$};
\draw[field,fill=purple!12] (0.0,0.64) rectangle (0.85,1.20) node[midway] {$h$};
\draw[field,fill=blue!12]   (0.85,0.64) rectangle (6.20,1.20) node[midway] {bag};
\draw[field,fill=green!14]  (6.20,0.64) rectangle (7.10,1.20) node[midway] {$\kappa_1$};
\draw[field,fill=teal!14]   (7.10,0.64) rectangle (8.00,1.20) node[midway] {$\kappa_2$};
\draw[field,fill=orange!18] (8.00,0.64) rectangle (9.80,1.20) node[midway] {ranks, out};

\node[lbl] at (-0.15,0.0) {large $h$};
\draw[field,fill=purple!12] (0.0,-0.28) rectangle (1.50,0.28) node[midway] {$h$};
\draw[field,fill=blue!12]   (1.50,-0.28) rectangle (2.90,0.28) node[midway] {bag};
\draw[field,fill=green!14]  (2.90,-0.28) rectangle (5.45,0.28) node[midway] {$\kappa_1$};
\draw[field,fill=teal!14]   (5.45,-0.28) rectangle (8.00,0.28) node[midway] {$\kappa_2$};
\draw[field,fill=orange!18] (8.00,-0.28) rectangle (9.80,0.28) node[midway] {$O(\log\Delta)$};

\draw[decorate,decoration={brace,amplitude=5pt,mirror},thick]
  (0.0,-0.46) -- (9.80,-0.46)
  node[midway,below=6pt,font=\scriptsize] {$(2\log h) + (\log n - h + 2\log h) + 2(\tfrac{1}{2}h - 2\log h) + O(\log\Delta) = \log n + O(\log\Delta)$ bits};
\end{tikzpicture}
\caption{A label at small and at large height. As $h$ grows, the bag name loses $h$ bits and the two cluster names gain $h$ bits between them.}
\label{fig:labels}
\end{figure}

All field lengths depend only on $h$, $n$ and $\Delta$, so reading the prefix $E(h)$ tells the decoder where each field in the suffix starts (Figure~\ref{fig:labels}). Writing $\mathit{Info}(x)$ for the ranks and out-entries in~(d), the final label is
\[
  \la(x) \;=\;
  \underbrace{E(h)}_{\text{prefix}} \;\circ\;
  \underbrace{\mathit{Bag}(b) \;\circ\; \kappa(K_1) \;\circ\; \kappa(K_2) \;\circ\; \mathit{Info}(x)}_{\text{suffix}},
\]
of total length $(2\log h + 1) + (\log n - h + 2\log h) + 2(\tfrac{1}{2}h - 2\log h) + O(\log \Delta) = \log n + O(\log \Delta)$ bits.

\paragraph{The decoder.}
Consider two labels $\la(x)$ and $\la(y)$. The decoder first reads the heights $h_x, h_y$ from the prefixes $E(h_x), E(h_y)$, and then extracts the bags $b_x, b_y$, the cluster names, the ranks, and the out-entries from the suffixes. It reports \textbf{true} if and only if some out-entry $(i, r, j)$ of $x$ and some non-empty cluster slot $B$ of $y$ satisfy:
\begin{enumerate}[label=(\roman*),itemsep=1pt,topsep=2pt,leftmargin=1.8em]
  \item $\kappa(K_i(x)) = \kappa(B)$;
  \item the $j$-th $T''$-neighbor of $b_x$ is $b_y$;
  \item $r$ equals the rank of $y$ in $B$;
\end{enumerate}
or symmetrically with $x$ and $y$ swapped; otherwise it reports \textbf{false}. Reading $h$ takes a leading-zero count, and each $1$-step $T''$-neighbor lookup takes $O(\log \Delta)$ time by Proposition~\ref{prop:capalbo}(4), so the decoder runs in $O(\log \Delta)$ time.

\begin{proof}[Proof of Theorem~\ref{thm:main}]
\emph{The decoder is correct.} If $xy$ is an edge, say oriented $x \to y$, then $x$ stores an out-entry $(i, r, j)$ for a cluster $K = K_i(x)$ containing both $x$ and $y$, and~(i)--(iii) hold with $B = K$. Conversely, suppose~(i)--(iii) hold for an out-entry $(i, r, j)$ of $x$ (recording an out-neighbor $z \in K_i(x)$ of $x$ in bag $g(z)$) and a cluster $B \ni y$. By~(ii), $g(z) = b_y$, so $K_i(x)$ has a vertex in bag $b_y$, and so does $B$ since it contains $y$. By~(i) the two clusters have the same name, so Lemma~\ref{lem:naming} gives $K_i(x) = B$. By~(iii), $z$ and $y$ have the same rank $r$ in this cluster, so $z = y$ and $xy$ is an edge.

\emph{Labels are distinct.} If $\la(x) = \la(y)$, then $x$ and $y$ are in the same bag, and their first clusters have the same name, so they are the same cluster by Lemma~\ref{lem:naming}. Their ranks in that cluster are equal too, so $x = y$.

\emph{The universal graph.} Let $U$ be the graph whose vertices are all bit strings of the form above, two of them adjacent if the decoder says so. Then every $G$ in the class is an induced subgraph of $U$. A bag of height $h$ contributes at most $(c\, M(h) + 1)^2 \cdot \Delta^{O(1)} = \Delta^{O(1)} (2^h / h^4)$ vertices to $U$, so by Proposition~\ref{prop:capalbo}(1),
\[
  |V(U)| \;\le\; \sum_{h \ge 1} O\!\left(\frac{h^2 n}{2^h}\right) \cdot \Delta^{O(1)} \left(\frac{2^h}{h^4}\right)
  \;=\; n \cdot \Delta^{O(1)} \sum_{h \ge 1} \frac{1}{h^2}
  \;=\; n \cdot \Delta^{O(1)}. \qedhere
\]
\end{proof}

\section{$k$-Planar Graphs and Remarks}

A graph is \emph{$k$-planar} if it can be drawn in the plane so that every edge crosses at most $k$ other edges.

\begin{corollary}\label{cor:kplanar}
For all fixed $k$ and $\Delta$, the $n$-vertex $k$-planar graphs of maximum degree at most $\Delta$ have an explicit induced-universal graph with $O_{k,\Delta}(n)$ vertices, that is, adjacency labels of $\log n + O_{k,\Delta}(1)$ bits with $O_{k,\Delta}(1)$-time decoding.
\end{corollary}

\begin{proof}
The proof of Theorem~\ref{thm:main} uses only four facts about $G$: its maximum degree is bounded, it has an orientation of bounded out-degree, it has a map into a bag graph as in Proposition~\ref{prop:capalbo}, and its class satisfies Theorem~\ref{thm:asdim} for some constant $D_0$. We check these for a $k$-planar graph $G$ of maximum degree $\Delta$.

First, any orientation of $G$ has out-degree at most $\Delta$, which costs $O(\Delta \log \Delta)$ bits in~(d). Second, draw $G$ with at most $k$ crossings per edge and replace every crossing by a new vertex. The result is a planar graph $G'$ of maximum degree at most $\max(\Delta, 4)$ with at most $n + k\Delta n / 4 = O(n)$ vertices, in which every edge of $G$ becomes a path of length at most $k + 1$. Apply Proposition~\ref{prop:capalbo} to $G'$, restrict the map to $V(G)$, and join any two bags at distance at most $k + 1$ in $T''$. In the new bag graph, adjacent vertices of $G$ go to equal or adjacent bags, degrees and height differences grow by a factor depending only on $k$ and $\Delta$, and properties~(1), (3) and~(4) hold with $O(n)$ in place of $n$. Finally, $k$-planar graphs have layered treewidth at most $6(k + 1)$~\cite{DEW17}, and every class of bounded layered treewidth has asymptotic dimension at most~$2$~\cite{BBEGLPS24}, so Theorem~\ref{thm:asdim} holds for $k$-planar graphs with a constant $D_0 = D_0(k)$.
\end{proof}

\begin{remark}
The $O(\log \Delta)$ term in Theorem~\ref{thm:main} is inherent to bounded-degree bag hosts. In any host with degree $D$, adjacent-bag capacity ratio $R$, capacity $M(h) = O(2^{h/2}/h^2)$, and $O(h^2 n / 2^h)$ bags of height $h$, a vertex of degree $d$ and its neighbors must lie at height $H \ge 2\log d - O(\log(DR))$; since total capacity at height $\ge H$ is $O(n 2^{-H/2})$, hosting $n/(d+1)$ disjoint stars $K_{1, d}$ forces $d \le \mathrm{poly}(DR)$, hence $DR = \Delta^{\Omega(1)}$. Thus Theorem~\ref{thm:main} improves on $\log n + O(\log\log n)$~\cite{Rot26b} precisely when $\Delta = (\log n)^{o(1)}$. Note also that while $U$ is explicit and decoding is fast, the exponent in $\Delta^{O(1)}$ is large and our proof only establishes the existence of the encoding, because Capalbo's simultaneous bisection~\cite[Theorem~3.2]{Cap02} uses the non-constructive Goldberg--West necklace-splitting theorem. Finally, our $U$ has $\Theta_\Delta(n^{3/2}/\log^4 n)$ edges (fixing $b_y$ and $\kappa(B)$ leaves $y$'s second cluster name free over $O(M(h))$ values); whether bounded-degree planar graphs admit an induced-universal graph with simultaneously $O_\Delta(n)$ vertices and $O_\Delta(n)$ edges (improving the $n^{1+o(1)}$ bound of Dujmovi\'c et~al.~\cite{DGJMMW26} for minor-closed classes) remains open.
\end{remark}

\section*{Acknowledgments}

The author used AI assistants (Claude by Anthropic and Gemini by Google) to develop and check parts of the arguments and to edit the text. The author has verified all proofs and takes full responsibility for the content.

\bibliographystyle{plain}

\end{document}